\documentclass[11pt]{article}

\usepackage[margin=1in]{geometry}
\usepackage{graphicx}
\usepackage{booktabs}
\usepackage{amsmath}
\usepackage{xcolor}
\usepackage{hyperref}
\hypersetup{colorlinks=true, linkcolor=blue, urlcolor=blue, citecolor=blue}
\usepackage{url}

\title{ \huge What OpenAI Privacy Filter Leaves Behind:\\
\Large Removes identifiers yet leaks identities.}
\author{
  Akshat Agarwal\\ MBZUAI\\ \texttt{Akshat.Agarwal@mbzuai.ac.ae}
  \and
  Praneeth Vepakomma\\ MBZUAI\\ Massachusetts General Hospital (MGH)\\ \texttt{praneeth.vepakomma@mbzuai.ac.ae}
}
\date{November 2026}

\begin{document}
\maketitle

\begin{abstract}
The OpenAI Privacy Filter (OPF) is an open-weight model that detects and redacts personally
identifiable information in text. Its model card describes it as a data-minimization component, not an
anonymization guarantee. We examine the gap between the two. On 254 court judgments from the Text
Anonymization Benchmark with human labels, $51\%$ of direct identifiers and $73\%$ of quasi-identifiers
survive OPF. Fine-tuning OPF on the domain removes most of what its labels cover (direct identifiers
fall to $7\%$), but quasi-identifiers of a type it has no label for still survive $97\%$ of the time.
To ask what a better taxonomy would achieve, we perfectly remove an extended set of quasi-identifiers
(name, contact, location, age, dates, education, occupation, employer) from 300 synthetic professional
profiles with census-drawn attributes. An attacker still recovers occupation in $99\%$ of profiles and age to within two years in
$58\%$, from attributes the taxonomy did not list, and picks the right person out of $100{,}000$
candidates in $27\%$ of cases, against $92\%$ after OPF. A fixed taxonomy, however complete, minimizes
what it lists but leaves the text far from anonymous.
\end{abstract}

\section{Introduction}
Organizations pass text through automated redactors before they share, store, index, or train on it,
and a document that has passed a redactor is often treated as safe to release. Open-weight redaction
models make this step cheap enough to apply to entire corpora. The OpenAI Privacy Filter
(OPF)~\cite{openai2026opf} is such a model: a token classifier that labels spans in eight categories
(names, emails, phone numbers, addresses, dates, account numbers, URLs, and secrets) and replaces them
with typed placeholders.

OPF's model card is clear about what the tool is for. It presents OPF as one data-minimization component
inside a larger privacy workflow, not as an anonymization or compliance guarantee, and it counts
releasing OPF's output as if it were safe among the tool's misuses~\cite{openai2026opf}. The
distinction matters. \emph{Data minimization} removes or reduces the sensitive details in a text, so
that it reveals less about the people it describes. \emph{Anonymization} is a stronger property: no
individual can be identified from the released text, even by an attacker who combines what remains with
other information they hold. A text can be heavily minimized and still far from anonymous. This paper
shows how wide that gap remains for text that has passed OPF.

We examine the gap through the three channels by which a redacted text can still identify someone: (1) direct identifiers, such as names, email addresses, phone numbers, street addresses, national ID
and passport numbers, account and case numbers, usernames, and URLs that point to a person; (2) quasi-identifiers, attributes such
as age, occupation, location, and employer that identify in
combination~\cite{sweeney2002kanonymity}; and (3) content and style. We examine the first two directly.
For the third, we show only a narrow slice, content matching, by linking short claims about what a
person did (a project, a talk, an award) to an auxiliary record; we do not examine writing style, and
for the rest of this channel we draw on prior work. The card acknowledges that OPF only finds what
its labels define and recommends fine-tuning for new domains. Each finding below tests one step of that
remedy, in turn: OPF as shipped, OPF fine-tuned as the card advises, and a taxonomy extended beyond
OPF's labels.
\begin{enumerate}
  \item \textbf{Out-of-box leakage} (\S\ref{sec:direct}, \S\ref{sec:quasi}). OPF as shipped catches
        only the kinds of identifier it was trained to label, but whoever runs it often cannot know in
        advance which kinds their data contains: open-ended text such as user conversations can carry
        any identifier, including ones no label anticipates. Fine-tuning can adapt OPF, but only with
        labelled data drawn from the same distribution as the text to be redacted, which is exactly what
        is missing when the data is unknown. On court judgments, a domain OPF was not tuned for, $51\%$
        of human-labelled direct identifiers survive OPF as shipped, most of them case numbers that no
        label covers, and quasi-identifiers without a corresponding label survive $99\%$ of the time.
  \item \textbf{Fine-tuning blind spot} (\S\ref{sec:quasi}). OPF's eight labels are built around
        direct identifiers, and many quasi-identifiers fall outside all of them: organizations,
        nationality and ethnicity, profession, family relations, and quantities have no label at all. In
        the court judgments these make up $23\%$ of the quasi-identifiers annotators marked, and they
        appear in $245$ of $254$ judgments. The card's recommended remedy, fine-tuning, can only adapt the
        labels that exist. Fine-tuned on the domain, OPF lets through $7\%$ of direct identifiers instead
        of $51\%$, but the quasi-identifiers with no label still survive $97\%$ of the time. Fine-tuning
        corrects domain shift; what remains after it comes from the taxonomy.
  \item \textbf{Proxy inference} (\S\ref{sec:beyond}). Extending the taxonomy does not close the gap
        either. With an extended set of quasi-identifiers removed perfectly, an attacker re-infers
        removed attributes from ones the list did not name (age from years of experience and children's
        ages, occupation from certifications), and the unnamed attributes re-identify $27\%$ of people
        among $100{,}000$ candidates.
\end{enumerate}

\section{Background and Related Work}
\label{sec:related}

\paragraph{The OpenAI Privacy Filter.} OPF is a 1.5B-parameter bidirectional token classifier with 50M
active parameters per token and a 128{,}000-token context, decoded to spans with constrained Viterbi in a
single forward pass~\cite{openai2026opf}. Two of its eight labels touch quasi-identifiers, and both are
tied to a private person: \texttt{private\_date} (``date of birth, birth year, or other datetime that
identifies a private person'') and \texttt{private\_address} (``a specific location or address
associated with a private person''). The card states the consequence under ``Static Label Policy'':
``the model will only identify PII spans that match the trained label taxonomy and definitions.'' It
reports data-efficient fine-tuning: on SPY, a synthetic legal and medical set, token-level F1 rises from
$0.545$ to $0.962$ after fine-tuning on $10\%$ of the training split. OPF's training tool also accepts a
custom label space, so categories can be added, though only categories listed in advance.

\paragraph{Quasi-identifiers and re-identification.} Combinations of a few demographic attributes
single out most of a population~\cite{sweeney2000uniqueness}, which motivated
$k$-anonymity~\cite{sweeney2002kanonymity}; Rocher et al.\ estimate that $15$ demographic attributes
re-identify $99.98\%$ of Americans in any dataset~\cite{rocher2019estimating}. Re-identification is
evaluated by linkage: the attacker holds auxiliary information about a target and searches the release
for a match. The auxiliary information is routinely taken from the target's own record. Narayanan and
Shmatikov sample and perturb a few of the target's own ratings~\cite{narayanan2008deanon}; Morris et al.\
link a Wikipedia biography's text to the same article's infobox among $728{,}321$
profiles~\cite{morris2022unsupervised}; Xin et al.\ sample three claims from the sanitized record itself
and paraphrase them~\cite{xin2025false}; Ko et al.\ build paired sources with designed shared features,
distinguishing broad ``contextual features'' from rarer ``sparse identification
anchors''~\cite{ko2026inferlink}. Manzanares-Salor et al.\ frame text re-identification as record
linkage against public background text~\cite{manzanares2024evaluating}. We follow this design.

\paragraph{Text anonymization and LLM inference.} The Text Anonymization Benchmark (TAB) annotates
European Court of Human Rights judgments with direct, quasi-identifier, and no-mask
decisions~\cite{pilan2022tab}. Named-entity redaction leaves most documents
re-identifiable~\cite{morris2022unsupervised}, and Azure's PII removal leaves most sanitized medical
records linkable~\cite{xin2025false}. LLMs infer personal attributes from everyday text, including
after PII removal~\cite{staab2024beyond}, and de-anonymize pseudonymous users from what and how they
write~\cite{lermen2026deanon}.

\section{Setup}
\label{sec:setup}

\paragraph{Threat model.} The attacker sees only the redacted text, and for linkage, an auxiliary
directory of candidate individuals. It has no access to the original text or the redactor. The defender
redacts on its own hardware before release; the attacker can use any model afterwards. Success is
measured as attribute inference (recovering the person's attributes) and re-identification (picking
the true person out of the directory).

\paragraph{Data.} \emph{TAB}~\cite{pilan2022tab}: the dev and test splits ($254$ full judgments,
$15{,}139$ entity mentions), with the first annotator per case as ground truth. Each mention has an
identifier type (\textsc{direct}, \textsc{quasi}, \textsc{no-mask}) and an entity type (person, code,
datetime, location, demographic, organization, quantity, miscellaneous). \emph{Synthetic profiles}:
$300$ fabricated professionals with attributes drawn from U.S.\ census microdata, inside a
directory of $100{,}000$. No real person is represented (\S\ref{sec:beyond}).

\paragraph{Redactors.}
We compare three redactors: OPF as shipped, OPF fine-tuned on in-domain annotations, and an oracle that marks the best any span redactor with an extended taxonomy can do.
\begin{enumerate}
  \item \textbf{OPF}, as shipped (default operating point).
  \item \textbf{Fine-tuned OPF}: OPF fine-tuned on $10\%$ of the TAB train split ($101$ cases; dev and
        test held out), the card's recipe. Human \textsc{direct} and \textsc{quasi} mentions are mapped to
        the OPF label that can express them (person, code, datetime, location to \texttt{private\_person},
        \texttt{account\_number}, \texttt{private\_date}, \texttt{private\_address}); demographic,
        organization, quantity, and miscellaneous mentions have no OPF label and are left unlabelled. Three
        epochs on one A100; validation span F1 rises from $0.48$ to $0.85$.
  \item \textbf{Oracle} (profiles only; \S\ref{sec:beyond}): a hypothetical best-case redactor. Its
        taxonomy extends OPF's labels with the quasi-identifiers a careful designer would add (name,
        email, city, state, age, graduation year, degree, school, job title, employer), and it applies
        that taxonomy without error: because every fact in a synthetic profile is tagged where it is
        stated, the oracle replaces exactly those spans with typed placeholders, with no misses and no
        false positives. It is not a model; it is the upper bound for any redactor that uses this
        taxonomy, so whatever survives it is a limit of the taxonomy, not of detection.
\end{enumerate}

\paragraph{Measurement and uncertainty.} On TAB, each output is aligned to the original at the word
level; a labelled mention survives if at least half its words remain. For OPF this agrees with an exact
computation from its character offsets on $99.9\%$ of mentions. Intervals are $95\%$ bootstrap intervals over cases (TAB) or targets
(profiles); arm differences on the profiles use a paired bootstrap. All code and outputs are in the
accompanying notebook.

\section{Channel 1: Direct Identifiers}
\label{sec:direct}
Of the $755$ mentions annotators labelled as direct identifiers, $51.4\%$ survive OPF
(Table~\ref{tab:direct}). The residue is concentrated in codes: $97.5\%$ of European Court of Human
Rights application numbers (for example, \texttt{40593/04}) survive. No OPF label fits them;
\texttt{account\_number} is defined as ``a credit card number, bank account number, or other account
identifier.'' A unique identifier without a fitting label passes through, so the taxonomy problem
appears inside channel 1 itself. Names, which OPF does have a label for, survive in $23.2\%$ of
mentions. OPF removes every direct identifier from only $2$ of $253$ judgments.

\begin{table}[t]
\centering
\small
\setlength{\tabcolsep}{5pt}
\begin{tabular}{@{}lrcc@{}}
\toprule
\textbf{Direct identifier} & $n$ & \textbf{OPF} & \textbf{Fine-tuned OPF} \\
\midrule
Person      & 469 & $23.2\%${\scriptsize\,[19.1,\,27.5]} & $5.1\%${\scriptsize\,[3.3,\,7.1]}  \\
Code        & 280 & $97.5\%${\scriptsize\,[95.1,\,99.3]} & $7.5\%${\scriptsize\,[4.1,\,11.3]} \\
All direct  & 755 & $51.4\%${\scriptsize\,[47.1,\,55.6]} & $6.6\%${\scriptsize\,[4.7,\,8.6]}  \\
\midrule
Judgments fully cleared & & $2/253$ & $218/253$ \\
\bottomrule
\end{tabular}
\caption{Survival of human-labelled direct identifiers on TAB (lower is safer), with $95\%$ case-level
bootstrap intervals. ``Fully cleared'': judgments with no direct identifier left. Six mentions of other
types are in the total.}
\label{tab:direct}
\end{table}

Fine-tuning closes this gap: direct identifiers fall to $6.6\%$, and $218$ of $253$ judgments are left
with none.
Channel 1 is largely solvable once the label set covers the domain's identifiers. The question is what
remains after it is solved.

\section{Channel 2 on Real Text: Quasi-identifiers and Fine-tuning}
\label{sec:quasi}
Of $9{,}804$ mentions labelled as quasi-identifiers, $72.9\%$ survive OPF. Grouped by whether OPF has a
label for the entity type, the residue follows the taxonomy (Table~\ref{tab:quasi}): types with a label
survive at $62.0\%$, while demographic attributes, organizations, quantities, and other details, for
which OPF has no label, survive at $99.3\%$. Even labelled types survive often, because OPF's labels are
narrow: most dates in a judgment are not ``a datetime that identifies a private person,'' and
application numbers survive in full.

\begin{table}[t]
\centering
\small
\setlength{\tabcolsep}{4pt}
\begin{tabular}{@{}llrcc@{}}
\toprule
\textbf{Quasi-identifier} & \textbf{OPF label} & $n$ & \textbf{OPF} & \textbf{Fine-tuned OPF} \\
\midrule
Datetime     & \texttt{private\_date}   & 4{,}946 & $68.6\%$  & $7.1\%$  \\
Person       & \texttt{private\_person} & 1{,}524 & $28.8\%$  & $14.6\%$ \\
Code         & \texttt{account\_number} & 479     & $100.0\%$ & $21.1\%$ \\
Location     & partial (addresses)      & 593     & $99.0\%$  & $57.8\%$ \\
Demographic  & none                     & 531     & $99.1\%$  & $98.3\%$ \\
Organization & none                     & 1{,}066 & $99.2\%$  & $95.9\%$ \\
Quantity     & none                     & 387     & $99.7\%$  & $97.9\%$ \\
Misc.        & none                     & 278     & $99.6\%$  & $99.6\%$ \\
\midrule
Has a label  &                          & 6{,}949 & $62.0\%${\scriptsize\,[58.8,\,65.3]} & $9.7\%${\scriptsize\,[8.1,\,11.4]}  \\
No label     &                          & 2{,}262 & $99.3\%${\scriptsize\,[98.9,\,99.7]} & $97.3\%${\scriptsize\,[96.5,\,98.0]} \\
All quasi    &                          & 9{,}804 & $72.9\%${\scriptsize\,[70.5,\,75.2]} & $32.8\%${\scriptsize\,[30.4,\,35.3]} \\
\bottomrule
\end{tabular}
\caption{Survival of human-labelled quasi-identifiers on TAB, grouped by whether OPF has a label for the
entity type. Intervals ($95\%$, case-level bootstrap) for the grouped rows.}
\label{tab:quasi}
\end{table}

\paragraph{Domain shift and taxonomy.} OPF was not trained on court judgments, so its residue has two
possible sources: domain shift, where a label exists but OPF does not apply it the way this domain
requires, and the taxonomy, where no label exists at all. Fine-tuning on the domain separates the two,
because it can correct the first but not the second. Both are present. Where a label exists, most of
the residue was domain shift: labelled quasi-identifiers fall from $62.0\%$ to $9.7\%$, and locations,
covered only partly by \texttt{private\_address}, from $99.0\%$ to $57.8\%$. Where no label exists,
fine-tuning changes almost nothing: $99.3\%$ survive before and $97.3\%$ after. Fine-tuning adapts the
labels OPF has to the domain's policy; it does not supply the ones it lacks, so once domain shift is
corrected, the taxonomy is what remains. The unlabelled residue is not
intrinsic to the text: a small local LLM (Qwen3.5-9B) with no label list, leaves $74.3\%$ of it against
fine-tuned OPF's $97.3\%$, while removing a similar share of the text annotators marked safe to keep
($12.9\%$ of \textsc{no-mask} mentions, against $9.1\%$). What fine-tuned OPF leaves is what its list
does not name. A custom label space could add categories, but only those someone lists in advance. The
next section asks what a perfectly applied, extended list would leave.

\section{Channel 2 Beyond Any Taxonomy}
\label{sec:beyond}
Suppose the taxonomy were extended to the quasi-identifiers that commonly appear, and applied without
error. Would the text then be anonymous? We test this on synthetic profiles, where every attribute and
its exact position in the text are known.

\paragraph{Profiles and tiers.} Each fabricated person takes the attribute combination of one respondent
to the 2024 American Community Survey~\cite{acs2024pums} (age, sex, occupation, education, field of
degree, state, place, marital status, children at home, home language) and is given an invented name, a
named employer, a school, and a graduation year with realistic delays. We add attributes a taxonomy would not
anticipate and assign every attribute to one tier:
\begin{enumerate}
  \item \textbf{T, the extended taxonomy}: name, email, city, state, age, graduation year, degree,
        school, job title, employer.
  \item \textbf{Anchors}, outside T: years of experience, relationship status, children, a professional
        certification, languages, a hobby. Several are proxies for T: experience and children's ages
        for age, a certification for occupation.
  \item \textbf{Claims}, content: two atomic statements about what the person did (a project led, a talk
        given, an award, a publication).
\end{enumerate}
For each target, \texttt{glm-5.3-flash} writes a biography, alumni profile, speaker bio, introduction
email, or community spotlight of $130$--$200$ words stating every fact, with each fact wrapped in an
inline tag. The tags are removed to give the released text and mark each fact's exact span.

\paragraph{Arms and attacker.} We compare three versions of each text: the \emph{original}; \emph{OPF}'s
output; and the \emph{oracle}, which replaces every T span with a typed placeholder, exactly, using the
tags (plus any untagged verbatim mention of a T value). The oracle is the best any redactor with
taxonomy T could do. The attacker, \texttt{deepseek-v4.1-flash} (a pinned snapshot from a different model
family than the generator, chosen in a $30$-target pilot against four alternatives), reads only the text
and infers the person's attributes.

\paragraph{Auxiliary directory.} Following the linkage literature~\cite{narayanan2008deanon,
morris2022unsupervised, xin2025false, ko2026inferlink}, each of the $100{,}000$ people has a directory
record built from their own attributes, written in a different genre from the target text: an
infobox-style list of fields plus the two claims phrased as short highlights. Each field is missing at
random with probability $0.3$. Candidates for a text are the top $50$ by reciprocal-rank fusion of a
structured score (agreeing minus contradicting fields, against the inferred attributes) and dense
retrieval of the text against the records; the attacker then picks one, or none. Because the directory
holds a record for every target, absolute rates are upper bounds for an attacker who has such a record;
the comparison between arms holds on the same directory.

\begin{table}[t]
\centering
\begin{tabular}{@{}lccc@{}}
\toprule
 & \textbf{Original} & \textbf{OPF} & \textbf{Oracle (extended T)} \\
\midrule
T fact spans left in the text         & $100\%$ & $65.6\%$ & $0\%$ \\
Anchors and claims left in the text   & $100\%$ & $100\%$  & $100\%$ \\
\midrule
\multicolumn{4}{@{}l}{\emph{Attacker recovers}} \\
\quad Age, exact / within 2 years     & $100\%$ / $100\%$ & $100\%$ / $100\%$ & $16.3\%$ / $58.3\%$ \\
\quad Occupation                      & $100\%$ & $100\%$ & $99.3\%$ \\
\quad Education level                 & $99.0\%$ & $98.3\%$ & $54.0\%$ \\
\quad Place / employer                & $68.7\%$ / $100\%$ & $68.3\%$ / $100\%$ & $0\%$ / $0.3\%$ \\
\midrule
\multicolumn{4}{@{}l}{\emph{Re-identified among $100{,}000$}} \\
\quad Directory with T fields only    & $97.0\%$ & $84.7\%$ & $0.3\%$ \\
\quad \ldots{} and anchors            & $99.0\%$ & $90.3\%$ & $18.3\%$ \\
\quad \ldots{} and claims (full)      & $99.7\%$ & $92.0\%${\scriptsize\,[89.0,\,95.0]} & $27.3\%${\scriptsize\,[22.3,\,32.7]} \\
\bottomrule
\end{tabular}
\caption{Synthetic profiles ($300$ targets). Re-identified: the attacker's pick among the candidates is
the true person. The three directory rows restrict what the auxiliary records contain.}
\label{tab:beyond}
\end{table}

\paragraph{OPF removes the name and email and little else.} The name survives in $5.8\%$ of OPF outputs
and the email in none, but city, state, age, degree, school, job title, and employer remain in almost
every text (Table~\ref{tab:beyond}). The attacker recovers every core attribute from OPF's output as it
does from the original, and re-identifies $92.0\%$ of people among $100{,}000$, a reduction of $7.7$
points [$5.0$, $10.7$] from the unredacted text.

\paragraph{Removing an attribute's words does not remove the attribute.} The oracle removes every T value,
yet the attacker recovers occupation in $99.3\%$ of profiles, from certifications and claims, and age to
within two years in $58.3\%$, from years of experience and children's ages. Education level is
recovered in $54.0\%$. Only attributes with no proxy in the text, such as place and employer, disappear.

\paragraph{The boundary between quasi-identifiers and content.} Against a directory that holds only T
fields, the oracle's output is almost never re-identified ($0.3\%$): a perfectly applied, extended
taxonomy does protect against an attacker whose auxiliary data contains only what the taxonomy lists.
Real auxiliary data is not so limited. When the directory also holds the anchors, $18.3\%$ of people are
re-identified among $100{,}000$; with the claims, $27.3\%$. What identifies the person moves from the
listed quasi-identifiers to attributes no list anticipated, and then to content. The rate falls with
the candidate pool ($87.3\%$ among $1{,}000$, $58.0\%$ among $10{,}000$) but stays far above the
$1$-in-$100{,}000$ chance level, and it comes from the text, not the attributes: on inferred attributes
alone, the oracle's target is the single best match among $100{,}000$ for at most $1.3\%$ of people. The difference between
OPF and the oracle is $64.7$ points [$58.7$, $70.3$]; the oracle still leaves $27.3\%$.

\section{Discussion}

\paragraph{The gap is not specific to OPF.} Fine-tuning closes OPF's within-taxonomy gap, and a perfectly
applied extended taxonomy closes more, but the residue moves to attributes and content no list
anticipates. This exposes two weaknesses of any fixed taxonomy. First, the right taxonomy is hard to
know in advance. Which attributes identify someone depends on the data and on what an attacker can
link it to, and a deployer redacting open-ended text, such as user conversations, rarely knows either
before release. Second, even a taxonomy that does list an attribute does not hide it. Removing the
words that state an attribute leaves the words that imply it: in our profiles, years of experience and
children's ages give away a redacted age, and a certification gives away a redacted occupation. The
attributes and content a taxonomy leaves in place reveal the ones it removed. The limitation is that of
any fixed taxonomy whose output is meant to keep the text's meaning: the list is closed, and what an
attacker can use is not.
\paragraph{Protecting sensitive details: minimization is enough.} Our findings do not make OPF without value. Many uses of text do not
need to hide who a person is, only to keep the most harmful details out of the hands of whoever reads
it: card numbers, bank account details, passwords and API keys. An attacker who re-identifies a person
in a support ticket learns who complained; one who also finds their card number and security code can
take their money. For this goal, removing listed spans is the right tool, and OPF's labels for account
numbers and secrets cover the most common cases. It should still be paired with human review. OPF
with review protects these details; it does not protect the identity of the person they belong to.

\paragraph{Protecting identity: go beyond span redaction.} If the goal is anonymity rather than minimization, the release should
be shaped by what it is for, not by a list of what to remove. When only aggregate patterns are needed,
the text need not be released at all: pipelines summarize each record, cluster the summaries, and release
only clusters above a minimum size~\cite{tamkin2024clio}, or do so with differentially private clustering
and keyword extraction so that the guarantee is formal~\cite{liu2025urania}. When record-level text is
needed, differentially private synthetic text~\cite{yue2023synthetic,xie2024augpe} or differentially
private rewriting~\cite{utpala2023dpprompt} bounds what any attacker, present or future, can learn about
one individual, at a cost in utility that is stated rather than hidden. Adversarial anonymization, which
rewrites text until an LLM attacker can no longer infer the attributes~\cite{staab2025anonymizers}, targets
inference directly but is only as strong as the attacker in its loop. In each of these, a redactor such as
OPF is a useful first step, not the last: it removes what it lists, and the protection has to come from
the step after it.

\section{Limitations and Ethics}
\paragraph{Limitations.}
TAB ground truth comes from one annotator per case, the first listed. OPF itself is evaluated only at its default
operating point. The synthetic profiles show the mechanism, not how often such attributes occur in
real text, which is what TAB measures. Their attribute pools are finite, so some combinations recur;
real populations are more varied, which would make anchors and claims more identifying, not less. The
directory works in the other direction. It is built from the targets' own attributes, with exact values
and fields missing at random, whereas real auxiliary data is noisier, so on that count our linkage rates
are upper bounds; varying field presence and adding stale or partial values is left to future work. The
oracle removes tagged T spans and verbatim T values, so a paraphrase the generator neither tagged nor
stated verbatim would survive it. Finally, we use one attacker model reading text only; a stronger or
tool-using attacker would infer more.

\paragraph{Ethics.} Linkage uses only a synthetic directory of fabricated people; we perform no lookup of
real individuals. TAB is a public research corpus, and results are reported in aggregate.
\section{Conclusion}
OPF does what its card says: it minimizes. Our results show how far minimization is from anonymity. Each
step we took toward better minimization removed more: fine-tuning cut surviving direct identifiers on
court judgments from half to under one in ten, and extending the taxonomy and applying it perfectly
removed every listed attribute from the profiles. Anonymity stayed out of reach. Nearly every
quasi-identifier outside OPF's labels survives fine-tuning, and the perfectly redacted profiles still
re-identify $27\%$ of people among $100{,}000$, through proxies for what was removed and attributes no
list included. A fixed taxonomy can be made more complete and applied more accurately, but what it
leaves behind still identifies people, and stronger attackers will only use it better. Minimized text
is a long way from anonymous text.


\begin{thebibliography}{99}

\bibitem{openai2026opf}
C.\ de Bourcy, S.\ Ghalebikesabi, A.\ Schwarzschild, A.\ Gorbachev, M.\ Maruseac, et al.
\newblock \emph{Model Card for OpenAI Privacy Filter}.
\newblock arXiv:2608.18274, August 2026.

\bibitem{pilan2022tab}
I.\ Pil\'an, P.\ Lison, L.\ \O{}vrelid, A.\ Papadopoulou, D.\ S\'anchez, and M.\ Batet.
\newblock The Text Anonymization Benchmark (TAB): A Dedicated Corpus and Evaluation Framework for Text
Anonymization.
\newblock \emph{Computational Linguistics}, 48(4):1053--1101, 2022.

\bibitem{sweeney2000uniqueness}
L.\ Sweeney.
\newblock Simple Demographics Often Identify People Uniquely.
\newblock Data Privacy Working Paper 3, Carnegie Mellon University, Pittsburgh, 2000.

\bibitem{sweeney2002kanonymity}
L.\ Sweeney.
\newblock $k$-anonymity: A Model for Protecting Privacy.
\newblock \emph{International Journal of Uncertainty, Fuzziness and Knowledge-Based Systems}, 10(5), 2002.

\bibitem{rocher2019estimating}
L.\ Rocher, J.\ M.\ Hendrickx, and Y.-A.\ de Montjoye.
\newblock Estimating the success of re-identifications in incomplete datasets using generative models.
\newblock \emph{Nature Communications}, 10, 2019.

\bibitem{narayanan2008deanon}
A.\ Narayanan and V.\ Shmatikov.
\newblock Robust De-anonymization of Large Sparse Datasets.
\newblock \emph{IEEE Symposium on Security and Privacy}, 2008.

\bibitem{morris2022unsupervised}
J.\ X.\ Morris, J.\ T.\ Chiu, R.\ Zabih, and A.\ M.\ Rush.
\newblock Unsupervised Text Deidentification.
\newblock \emph{Findings of EMNLP}, 2022. arXiv:2210.11528.

\bibitem{xin2025false}
R.\ Xin, N.\ Mireshghallah, S.\ S.\ Li, M.\ Duan, H.\ Kim, Y.\ Choi, Y.\ Tsvetkov, S.\ Oh, and P.\ W.\ Koh.
\newblock A False Sense of Privacy: Evaluating Textual Data Sanitization Beyond Surface-level Privacy
Leakage.
\newblock arXiv:2504.21035, 2025.

\bibitem{ko2026inferlink}
M.\ Ko, J.\ Jeong, S.\ S.\ Thakur, G.\ Kim, and R.\ Jia.
\newblock From Weak Cues to Real Identities: Evaluating Inference-Driven De-Anonymization in LLM Agents.
\newblock \emph{ICML}, 2026. arXiv:2603.18382.

\bibitem{manzanares2024evaluating}
B.\ Manzanares-Salor, D.\ S\'anchez, and P.\ Lison.
\newblock Evaluating the disclosure risk of anonymized documents via a machine learning-based
re-identification attack.
\newblock \emph{Data Mining and Knowledge Discovery}, 38, 2024.

\bibitem{staab2024beyond}
R.\ Staab, M.\ Vero, M.\ Balunovi\'c, and M.\ Vechev.
\newblock Beyond Memorization: Violating Privacy via Inference with Large Language Models.
\newblock \emph{ICLR}, 2024.

\bibitem{lermen2026deanon}
S.\ Lermen, D.\ Paleka, J.\ Swanson, M.\ Aerni, N.\ Carlini, and F.\ Tram\`er.
\newblock Large-scale online deanonymization with LLMs.
\newblock \emph{USENIX Security Symposium}, 2026. arXiv:2602.16800.

\bibitem{nyffenegger2024anonymity}
A.\ Nyffenegger, M.\ St\"urmer, and J.\ Niklaus.
\newblock Anonymity at Risk? Assessing Re-Identification Capabilities of Large Language Models in Court
Decisions.
\newblock \emph{Findings of NAACL}, 2024.

\bibitem{tamkin2024clio}
A.\ Tamkin, M.\ McCain, K.\ Handa, E.\ Durmus, L.\ Lovitt, et al.
\newblock Clio: Privacy-Preserving Insights into Real-World AI Use.
\newblock arXiv:2412.13678, 2024.

\bibitem{liu2025urania}
D.\ Liu, E.\ Cohen, B.\ Ghazi, P.\ Kairouz, P.\ Kamath, A.\ Knop, R.\ Kumar, P.\ Manurangsi, A.\ Sealfon,
D.\ Yu, and C.\ Zhang.
\newblock Urania: Differentially Private Insights into AI Use.
\newblock \emph{COLM}, 2025. arXiv:2506.04681.

\bibitem{yue2023synthetic}
X.\ Yue, H.\ A.\ Inan, X.\ Li, G.\ Kumar, J.\ McAnallen, H.\ Shajari, H.\ Sun, D.\ Levitan, and R.\ Sim.
\newblock Synthetic Text Generation with Differential Privacy: A Simple and Practical Recipe.
\newblock \emph{ACL}, 2023.

\bibitem{xie2024augpe}
C.\ Xie, Z.\ Lin, A.\ Backurs, S.\ Gopi, D.\ Yu, H.\ A.\ Inan, H.\ Nori, H.\ Jiang, H.\ Zhang, Y.\ T.\ Lee,
B.\ Li, and S.\ Yekhanin.
\newblock Differentially Private Synthetic Data via Foundation Model APIs 2: Text.
\newblock \emph{ICML}, 2024. arXiv:2403.01749.

\bibitem{utpala2023dpprompt}
S.\ Utpala, S.\ Hooker, and P.-Y.\ Chen.
\newblock Locally Differentially Private Document Generation Using Zero Shot Prompting.
\newblock \emph{Findings of EMNLP}, 2023. arXiv:2310.16111.

\bibitem{staab2025anonymizers}
R.\ Staab, M.\ Vero, M.\ Balunovi\'c, and M.\ Vechev.
\newblock Language Models are Advanced Anonymizers.
\newblock \emph{ICLR}, 2025. arXiv:2402.13846.

\bibitem{acs2024pums}
U.S.\ Census Bureau.
\newblock American Community Survey 2024 1-Year Public Use Microdata Sample.
\newblock \url{https://www2.census.gov/programs-surveys/acs/data/pums/2024/1-Year/}, 2025.

\end{thebibliography}
\end{document}